\documentclass[trackchanges, twocolumn]{aastex701}

\usepackage{acronym}
\usepackage{xspace}
\usepackage{amsmath}
\usepackage{hyperref}
\usepackage{xcolor}

\graphicspath{{./}{figures/}}

\definecolor{chmagenta}{rgb}{0.54, 0.17, 0.88}

\def\q{\ensuremath{q}\xspace}
\def\z{\ensuremath{z}\xspace}

\newcommand{\cca}{\affiliation{Center for Computational Astrophysics, Flatiron Institute, 162 Fifth Ave, New York, NY, 10010, USA}}
\newcommand{\cmu}{\affiliation{McWilliams Center for Cosmology and Astrophysics, Department of Physics, Carnegie Mellon University, Pittsburgh, PA 15213, USA}}
\newcommand{\Adler}{\affiliation{The Adler Planetarium, 1300 South DuSable Lake Shore Drive, Chicago, IL, 60605, USA}}
\newcommand{\CIERA}{\affiliation{Center for Interdisciplinary Exploration and Research in Astrophysics (CIERA), Northwestern University, 1800 Sherman Avenue, Evanston, IL, 60201, USA}}

\acrodef{GW}{gravitational wave}
\acrodef{BBH}{binary black hole}
\acrodef{BNS}{binary neutron star}
\acrodef{BHNS}{black hole--neutron star}
\acrodef{EM}{electromagnetic}
\acrodef{SNR}{signal-to-noise ratio}
\acrodef{DCO}{double compact object}
\acrodef{ZAMS}{zero-age main sequence}
\acrodef{SFH}{star formation history}
\acrodef{S/N}{signal-to-noise ratio}
\acrodef{PSD}{power spectral density}
\acrodef{ASD}{amplitude spectral density}
\acrodef{IMBH}{intermediate-mass black hole}

\acrodef{LIGO}{Laser Interferometer Gravitational-wave Observatory}
\acrodef{LVK}{LIGO Scientific, Virgo, and KAGRA Collaboration}
\acrodef{LISA}{Laser Interferometer Space Antenna}

\begin{document}

\title{Dual-Band Detection: Leveraging LISA to Predict Galactic Gravitational-Wave Sources with Decihertz Detectors}

\author[orcid=0009-0009-9373-3097]{Kira Baasch}
\Adler
\email[show]{kbaasch@adlerplanetarium.org}  

\author[orcid=0000-0002-0147-0835]{Michael Zevin} 
\Adler
\CIERA
\email{mzevin@adlerplanetarium.org}

\author[orcid=0000-0001-6147-5761]{Tom Wagg} 
\cca
\email{twagg@flatironinstitute.org}

\author[orcid=0009-0007-0344-3076]{Frank E.~Prince}
\cmu
\email{fep@andrew.cmu.edu}

\author[orcid=0000-0001-5228-6598]{Katelyn Breivik}
\cmu
\email{fakeemail2@google.com}

\begin{abstract}

The current landscape of gravitational-wave astronomy is limited to extragalactic sources. 
However, planned space-based GW detectors will revolutionize our understanding of compact binaries within the Milky Way. 
In this work, we model populations of double compact objects in the Milky Way, accounting for both binary stellar evolution and kinematics through the galactic potential. 
We derive estimates for the number of compact binary sources alive today in the Galaxy, as well as those detectable by LISA and the proposed decihertz mission DECIGO. 
We find that accounting for the kinematic evolution of compact binary systems has a minor impact on the overall number of detectable sources but does impact which sources are detectable. 
Corroborating previous results, we find that LISA may observe up to 60 binary black holes when optimistic assumptions are made for common envelope phases, as well as dozens of black hole--neutron star and binary neutron star systems. 
Given that fewer systems occupy the higher-frequency sensitivity range of DECIGO, it may detect up to 30 Milky Way compact binary systems given our fiducial population model, although individual realizations find no detectable binaries. 
However, the majority of DECIGO sources present themselves as viable dual-band detections, observable by both DECIGO and LISA simultaneously. 
Orbital eccentricity plays a major role in the detectability of dual-band sources, as compact binary systems with higher eccentricity have significant power at higher harmonic frequencies, making them broadband sources that span the sensitive frequency ranges of both LISA and DECIGO. 

\end{abstract}


\section{Introduction} 

The past decade has been a golden era in the discovery and understanding of compact binary systems containing black holes and neutron stars. 
The most recent catalog produced by the \ac{LVK}, GWTC-5, has brought the number of confident detections of merging compact objects to over $300$~\citep{2026arXiv260527223T} and has led to unprecedented constraints on the population properties of merging \ac{BBH} systems~\citep{2026arXiv260527226T}. 
We are also on the precipice of observing an additional deluge of compact binary systems: in addition to the imminent release of \ac{GW} sources from the final third of the \ac{LVK}'s fourth observing run (GWTC-6), forthcoming electromagnetic missions will open the discovery space to compact object systems in our own Galaxy. 
The \textsc{Gaia} mission's upcoming fourth data release (DR4) will contain binary solutions, with dozens to hundreds of anticipated observations of detached binary systems containing a black hole or neutron star component~\citep{2024NewAR..9801694E,2025PASP..137d4202N}. 
Furthermore, the Roman Space Telescope is expected to yield compact object observations, including those in isolation, through gravitational microlensing~\citep{2023AJ....165...96S,2024ApJ...965..138F}. 
Given the imminent and unprecedented increase of compact object observations in our own galaxy, now is an ideal time to investigate the Milky Way's massive-star fossil record and gauge how future \ac{GW} detectors will help to decipher it. 

Based on the spectral sensitivity of ground-based \ac{GW} detectors and the intrinsic rate of sources that are actively merging, current ground-based \ac{GW} observatories only observe compact binary coalescences outside of our Galaxy. 
On the other hand, planned space-based \ac{GW} detectors such as \ac{LISA} have the potential to observe a significant fraction of the Milky Way's compact binary population at orbital periods $\lesssim 1~\text{yr}$. 
Studies that have modeled massive-star binary populations predict that \ac{LISA} may see dozens to hundreds of Milky Way \ac{BBH}, \ac{BHNS}, and \ac{BNS} sources~\citep[e.g.,][and references therein]{2022ApJ...937..118W}. 
These systems, which can either be approximately stationary in frequency or exhibit significant frequency evolution throughout the course of the \ac{LISA} mission lifetime, can be localized with much better resolution than current \ac{GW} observations~\citep{2016MNRAS.462.2177K, Middleton+2026:2026ApJ..1010...19M}. 
Being observed earlier in the inspirals, they may also retain measurable eccentricity that is indicative of the formation pathway of a particular system and the binary physics, such as the magnitude of supernova kicks, that led to its observed orbital properties~\citep[e.g.,][]{2016ApJ...830L..18B,Nishizawa+2016:2016PhRvD..94f4020N,2018MNRAS.481.4775D}. 

Between the millihertz regime that missions like \ac{LISA} will be sensitive to and the high-frequency ($\gtrsim 10~\text{Hz}$) regime that ground-based detectors are sensitive to lies the decihertz \ac{GW} regime, $\sim 10^{-3} - 10^{1}~\text{Hz}$. 
Among many other science objectives, this frequency range may be crucial for observing \ac{IMBH} mergers with other \acp{IMBH} and super-massive black holes~\citep[e.g.,][and references therein]{2026IJMPD..3540005K}. 
Proposed space-based missions to access the decihertz regime include DECIGO~\citep{2011CQGra..28i4011K}, TianQin~\citep{2016CQGra..33c5010L}, and the Big Bang Observatory~\citep{2006CQGra..23.4887H}. 

Decihertz detectors also have the potential of observing Milky Way sources deeper into their inspiral history, with remaining inspiral times ranging from $\approx 3000~\text{yr}$ for \acp{BNS} to $\approx 100~\text{yr}$ for \acp{BBH} with $10~M_\odot$ components on circular orbits at a reference frequency of $10^{-2}~\text{Hz}$. 
Eccentric sources, which emit significant power at harmonics that are integer multiples of the fundamental \ac{GW} frequency (twice the orbital frequency), are also prime galactic sources for decihertz detection and inspiral over significantly shorter timescales~\citep{2018MNRAS.481.4775D}. 

In the wake of the first \ac{GW} observation, investigations were made into ``multi-band'' sources that could cross from the top of the \ac{LISA} frequency range and merge as sources for ground-based \ac{GW} detectors~\citep{2016PhRvL.116w1102S}. 
In doing so, they naturally cross through the sensitive frequency range of decihertz detectors. 
Given the overlapping spectral sensitivity of millihertz and decihertz missions, along with the prospect of compact binaries having eccentricity at birth, there is also a possibility that sources within the galaxy will be observable by both millihertz and decihertz detectors simultaneously. 
These ``dual-band'' sources may offer significant scientific value, such as improved detection significance, tighter localization, and improved parameter estimates through degeneracy breaking~\citep[e.g.,][]{2022MNRAS.514.4669S}. 

In this work, we investigate the likelihood of dual-band compact binary sources within the Milky Way that are observable by both \ac{LISA} and the proposed decihertz mission DECIGO. 
We perform population synthesis and galactic kinematics to model the properties, rates, and locations of such sources within the galaxy. 
We find that potentially dozens of Milky Way sources may be dual-band and observable by decihertz and millihertz missions simultaneously. 

The rest of this paper is organized as follows. 
In Section~\ref{sec:method}, we outline our binary-star population synthesis routines, the application of galactic kinematics and post-supernova trajectories for our binary systems, and observability calculations. 
Our projections for Milky-Way sources that are dual-band in DECIGO and \ac{LISA} are in Section~\ref{sec:results}. 
We show the predicted intrinsic properties of these sources in Section~\ref{sec:props}, discuss the implications of such detections in Section~\ref{sec:discussion}, and provide a summary of our key findings in Section~\ref{sec:conclusion}.

\section{Methodology} \label{sec:method}
We utilize the suite of population synthesis simulations described in \cite{Wagg+2026:underworldII} to predict the population of compact-object binaries detectable by \ac{LISA} in the Milky Way, extending this methodology to populations detectable by DECIGO in the Milky Way. 
The populations from \cite{Wagg+2026:underworldII} build upon methodologies of \citealt{2022ApJ...937..118W}, with updated binary population synthesis models using the \texttt{cogsworth} package~\citep[version 4.0.2,][]{2025ApJS..276...16W}. 
\texttt{cogsworth} combines the \texttt{COSMIC} rapid binary population synthesis code~\citep[version 4.2.1,][see Section~\ref{sec:methods_popsynth}]{2020ApJ...898...71B} with the galactic kinematics code \texttt{gala}~\citep[version 1.11.0,][see Section~\ref{sec:methods_kinematics}]{2017JOSS....2..388P}. 
As in \citealt{2022ApJ...937..118W}, \texttt{STROOPWAFEL} adaptive sampling~\citep{2019MNRAS.490.5228B} is employed to generate multiple statistically-independent realizations of the Milky Way, each containing distinct binary populations. 
Finally, we utilize the \texttt{LEGWORK} package~\citep[version 1.1.0,][]{2022JOSS....7.3998W,2022ApJS..260...52W} to compute the \ac{GW} detection quantities such as \acp{S/N} in \ac{LISA} and DECIGO.

\subsection{Initial Conditions of our Binary Populations}\label{sec:methods_popsynth}

A fundamental challenge in population synthesis is that desirable outcomes --- in this case, double compact objects alive today with orbital frequencies in the $\sim 10^{-5}-10^{1}~\text{Hz}$ range --- are extremely rare when drawn over the full parameter space of initial conditions. 
The typical Monte Carlo approach would require sampling billions of binary systems to obtain statistically significant \ac{DCO} populations of interest. 
Thus, the populations used in this work utilize the \texttt{STROOPWAFEL} framework~\citep{2019MNRAS.490.5228B}, which is designed to extract rare outcomes from astrophysical populations through iterative importance weighting, to produce a statistically significant sample of \acp{DCO}. 

Using the star formation history and metallicity evolution from \cite{2015MNRAS.449.3479S}, we generate 2610 independent realizations of Milky Way compact binary populations.
Each of these realizations contains an independent sample of $2 \times 10^5$ weighted binary draws from a \texttt{STROOPWAFEL} catalog designed to target double compact binaries; the weights associated with each system through adaptive importance sampling, $w_\text{AIP}$, correspond to an individual system's likelihood of being drawn from the assumed \ac{ZAMS} initial conditions, and are used to ensure that the statistics of the final population correctly reflect the original sampled distribution. 
In each realization, binaries are distributed in the model Milky Way in birth time, birth radius, and metallicity according to \cite{2015MNRAS.449.3479S}. 
An additional weight, $w_\text{MW}$, is given to each binary based on the probability of forming a star of a given metallicity at a particular birth time and birth radius, making the total weighted contribution of each binary system 
\begin{equation}\label{eq:weights}
    w_\text{total}=w_\text{AIP} \cdot w_\text{MW}
\end{equation}
These weights ensure that our final population statistics reflect both \texttt{STROOPWAFEL}'s rare-event sampling and the metallicity distribution and evolution of the Milky Way; see~\citealt{Wagg+2026:underworldII} for more details. 

\subsection{Evolving Binaries from ZAMS to DCO Formation}\label{subsec:binary_evolution}

Thus far, we have discussed how we draw properties of initial \ac{ZAMS} binaries, as well as their birth time and location in our Milky Way realizations. 
To attain populations of double compact objects that are alive today, \cite{Wagg+2026:underworldII} used \texttt{cogsworth}'s implementation of the \texttt{COSMIC} rapid binary evolution code~\citep{2020ApJ...898...71B}, which is based on the single-star tracks and binary evolution prescriptions of BSE~\citep{2002MNRAS.329..897H}. Our binary interaction assumptions follow the optimistic common envelope variation from \citet{Wagg+2026:underworldII}, which uses the default settings in \texttt{COSMIC} \texttt{v4.2.0} except assuming an optimistic common envelope assumption. 
Thus, our main results depict where Hertzsprung Gap donor stars are not assumed to lead to a merger if they initiate a common envelope~\citep{2008ApJS..174..223B}, although we provide additional numbers for the pessimistic common envelope scenario (the fiducial model in \citealt{Wagg+2026:underworldII}) later in the text.

After both stars in the binary have become compact objects, we apply several filters to identify the \acp{DCO} of interest. 
First, we only retain systems that are still bound and have not yet merged at present day. 
Second, we only consider binaries containing black holes and/or neutron stars. 
Lastly, we filter based on the \ac{GW} frequency of the systems at present day to only preserve systems with frequencies $f_\text{GW} \geq 10^{-6}~\text{Hz}$, which approximately corresponds to the bottom end of the \ac{LISA} band. 
Since DECIGO is sensitive to even higher frequencies, there is no need to do a separate cut for decihertz-detectable sources. 

\begin{figure}[t!]
    \centering
    \includegraphics[width=\columnwidth]{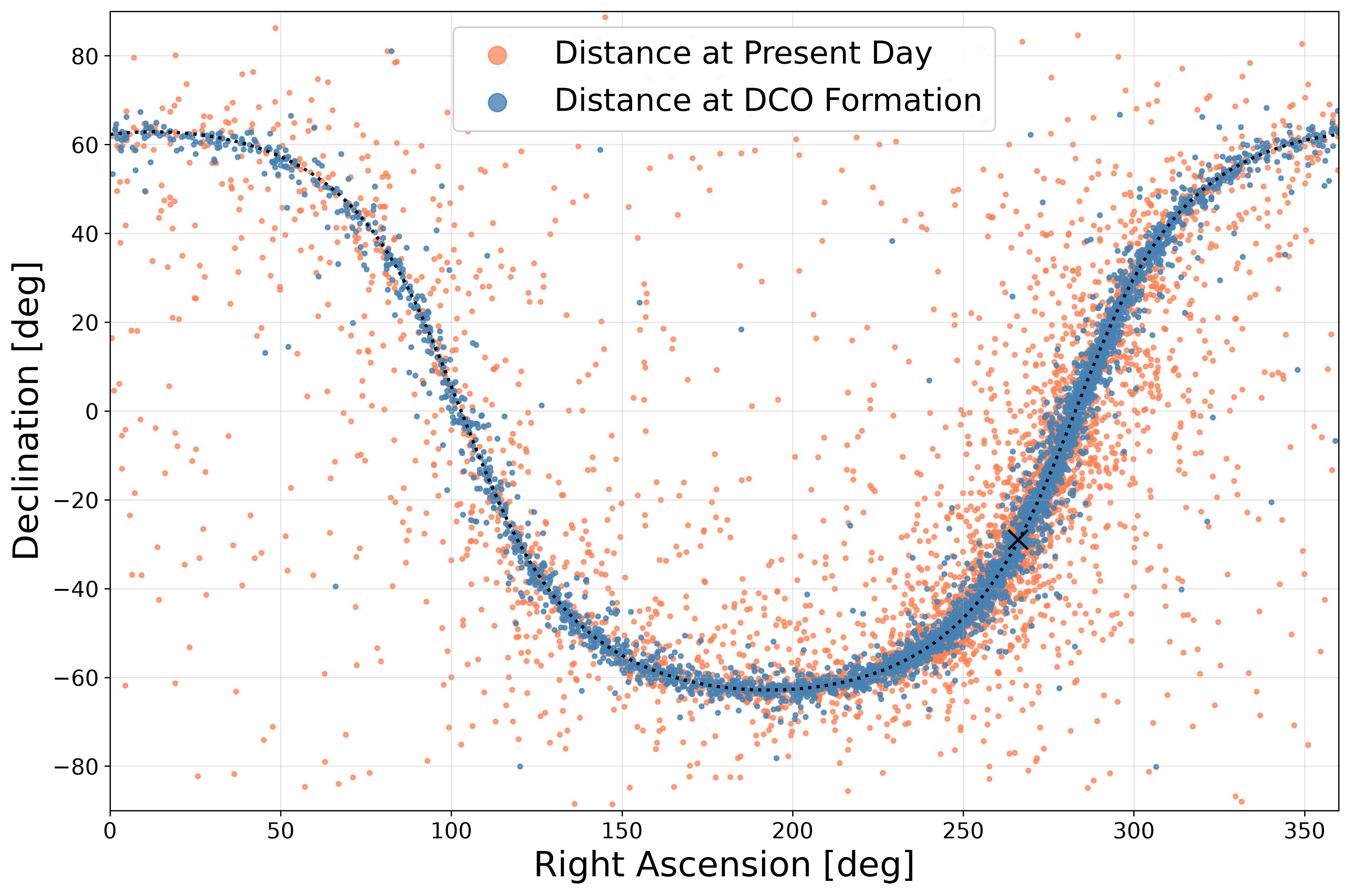}
    \caption{Initial distribution of DECIGO-detectable sources on the sky (blue) and final location of DECIGO-detectable sources following their kinematic evolution (orange). The dashed black line marks the galactic plane and the black marker shows the location of the galactic center; a higher density of systems is clearly seen in directions towards the galactic center. }
    \label{fig:gala}
\end{figure}

\begin{figure*}[t]
    \centering
    \includegraphics[width=\textwidth]{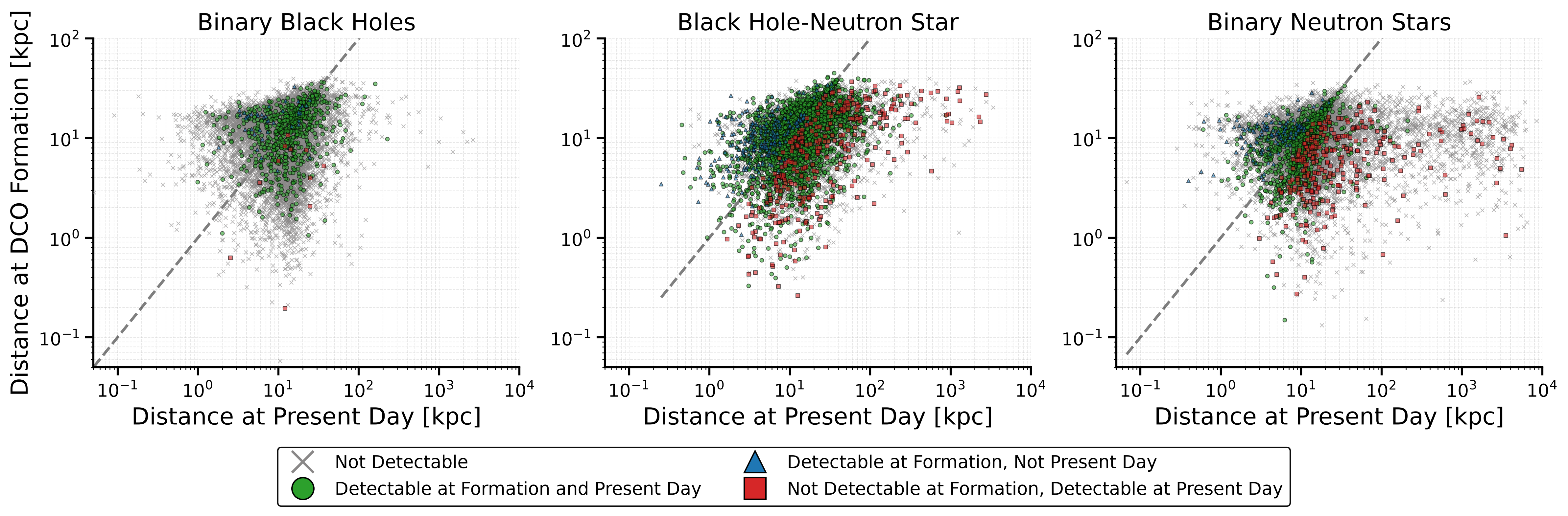}
    \caption{Source distances of bound \acp{BBH} (left), \acp{BHNS} (center), and \acp{BNS} (right) with and without kinematic evolution applied. Colored markers indicate whether a given system was detectable before and/or after the kinematic evolution, with gray markers showing the full distribution that is not detectable either before or after the kinematic evolution. In each panel, the points represent a demonstrative, random sample of $10^4$ binaries from our full population with harmonic contribution above a \ac{GW} frequency of $10^{-3}~\text{Hz}$, and is not representative the true number of detectable sources in the Milky Way. The black dashed line marks the one-to-one relation where all systems would lie if the dynamical evolution in the galaxy was not accounted for. }
    \label{fig:histgala}
\end{figure*}

\subsection{Galactic Kinematics}\label{sec:methods_kinematics}
DCOs are kinematically evolving through the galactic potential of the Milky Way, throughout both the stellar evolution and after double compact objects are formed.
The positions and velocities of systems evolving through the Milky Way's Galactic potential are traced using \texttt{cogsworth}'s galactic evolution capabilities, which rely on the kinematic evolution routines of \texttt{gala}~\citep{2017JOSS....2..388P}. 
The \textsc{MilkyWayPotential} model (version 2) from \texttt{gala}, which is based on data from \cite{2019ApJ...871..120E}, is used for the kinematic models of \cite{Wagg+2026:underworldII} and this work. 
Further details regarding the Galactic kinematic modeling can be found in \cite{Wagg+2026:underworldII}.

The inclusion of realistic galactic dynamics through \texttt{gala} changes and reshapes the location at which \acp{DCO} are observed. 
In Figure~\ref{fig:gala}, we show sources detectable by DECIGO from our combined populations of binary sources (see Section~\ref{subsec:gw_detection}). 
We compare two separate scenarios: no galactic dynamics, where binaries retain their birth positions, and full galactic dynamics, where binaries are integrated through the Milky Way potential from formation to the present day. 
The difference in their distances relative to the Solar System, as well as their DECIGO detectability with and without applying galactic kinematics, is shown in Figure~\ref{fig:histgala}. 
We find that incorporating Galactic kinematics has a minor impact on the number of sources detectable by DECIGO (see Section~\ref{subsec:gw_detection} on how detectability is calculated). 
Considering all of our \ac{DCO} sources together, we find $2.0\%$ are detectable at their birth positions as opposed to $1.8\%$ at their locations today, a percent difference at the $10\%$ level. 
Differences in detectability between birth and current location based on source class (e.g., \ac{BBH}, \ac{BHNS}, and \ac{BNS}) are within statistical uncertainties.

\subsection{Emission and Detection of Gravitational Waves}\label{subsec:gw_detection}
We calculate \acp{S/N} and harmonic content to assess the detectability of systems in \ac{LISA} and DECIGO using \texttt{legwork}, a Python package designed to compute the evolution and detectability of stellar-origin GW sources with space-based detectors~\citep{2022JOSS....7.3998W, 2022ApJS..260...52W}. 
For each binary system at the present day, \texttt{legwork} computes the GW strain amplitude as 
\begin{equation}
    h_{0,n} = \frac{2^{28/3}}{5}\frac{(G\mathcal{M}_c)^{10/3}}{c^{8}D_\text{L}^{2}} \frac{g(n,e)}{n^{2}}(\pi f_{\text{orb}}^{4/3})
\end{equation}
where $f_\text{orb}$ is the orbital frequency, $D_\text{L}$ is the luminosity distance to the source,\footnote{For Milky Way sources (or any source not in the Hubble flow), $D_{L}$ is equivalent to the proper distance to the source.} ${\mathcal{M}_c=(m_1 m_2)^{3/5} / (m_1+m_2)^{1/5}}$ is the chirp mass, and $g(n,e)$ is a function of the harmonic number and eccentricity~\citep{1963PhRv..131..435P}. 

The \ac{PSD} for each detector is constructed within \texttt{legwork}. 
For \ac{LISA} and DECIGO, we use the analytical forms of the \ac{PSD} from \citealt{2019CQGra..36j5011R} and \citealt{2011PhRvD..83d4011Y,2017PhRvD..95j9901Y}, respectively. 
We also include foreground confusion noise in both detectors according to the models of \citealt{2021PhRvD.104d3019K}. 
Perfectly circular binaries emit \acp{GW} only at twice the orbital frequency, i.e. the $n=2$ harmonic, where $n = f_\text{GW} / f_\text{orb}$. Eccentric binaries, on the other hand, emit \acp{GW} across a broad frequency range that corresponds to higher harmonics of the orbital frequency. 
Rather than considering only the fundamental $n=2$ harmonic, we calculate the characteristic strain and \ac{S/N} contributions from harmonics up to the maximum harmonic $n_\text{thresh}$ necessary to account for $99\%$ of the total integrated characteristic strain. 

For each source, we calculate the characteristic strain, $h_c$, and the spectral strain amplitude, $h_0$, for all harmonics up to $n_\text{thresh}$ as in \citealt{PhysRevD.69.082005}: 
\begin{equation}
    h_{c,n}=\frac{1}{\left(\pi D_{L}^2\right)}\left(\frac{2G}{c^{3}}\frac{\dot{E}_{n}}{\dot{f}_{n}}\right)\label{hc}.
\end{equation}
Where $\dot{E_{n}}$ is the power radiated to the $n$th harmonic as described by \citep[][Equation 19]{2022ApJS..260...52W}, and $\dot{f_{n}}$ is the rate of change of the $n$th harmonic frequency.
The strain of each harmonic can then be evaluated at its corresponding frequencies ($f_\text{GW,n} = n\,f_\text{orb}$) using the specified instrument sensitivity curves. 
We can calculate the \ac{S/N} contribution from each harmonic\footnote{Note that this equation in not applicable for frequency-evolving sources.} as
\begin{equation}
    \text{S/N}_\text{n}=\sqrt{\frac{h_{0,\text{n}}^2\cdot t_{\text{obs}}}{S_\text{n}(f_\text{n})}}\label{S/Neq}
\end{equation}
where $S_n(f_n)$ is the noise power spectral density evaluated at the $n$-th harmonic frequency and $t_\text{obs}$ is the observation period assumed for each detector, which we assume to be $8~\text{yr}$ in accordance with \citep{Wagg+2026:underworldII}.
For each binary system, we also identify which harmonic contributes the most \ac{S/N}, recording both this peak harmonic index $n_\text{max}$, as well as the corresponding \ac{S/N} value, harmonic frequency, characteristic strain, and associated power spectral density at the harmonic frequency. 

\begin{figure}[t!]
    \centering
    \includegraphics[width=\columnwidth]{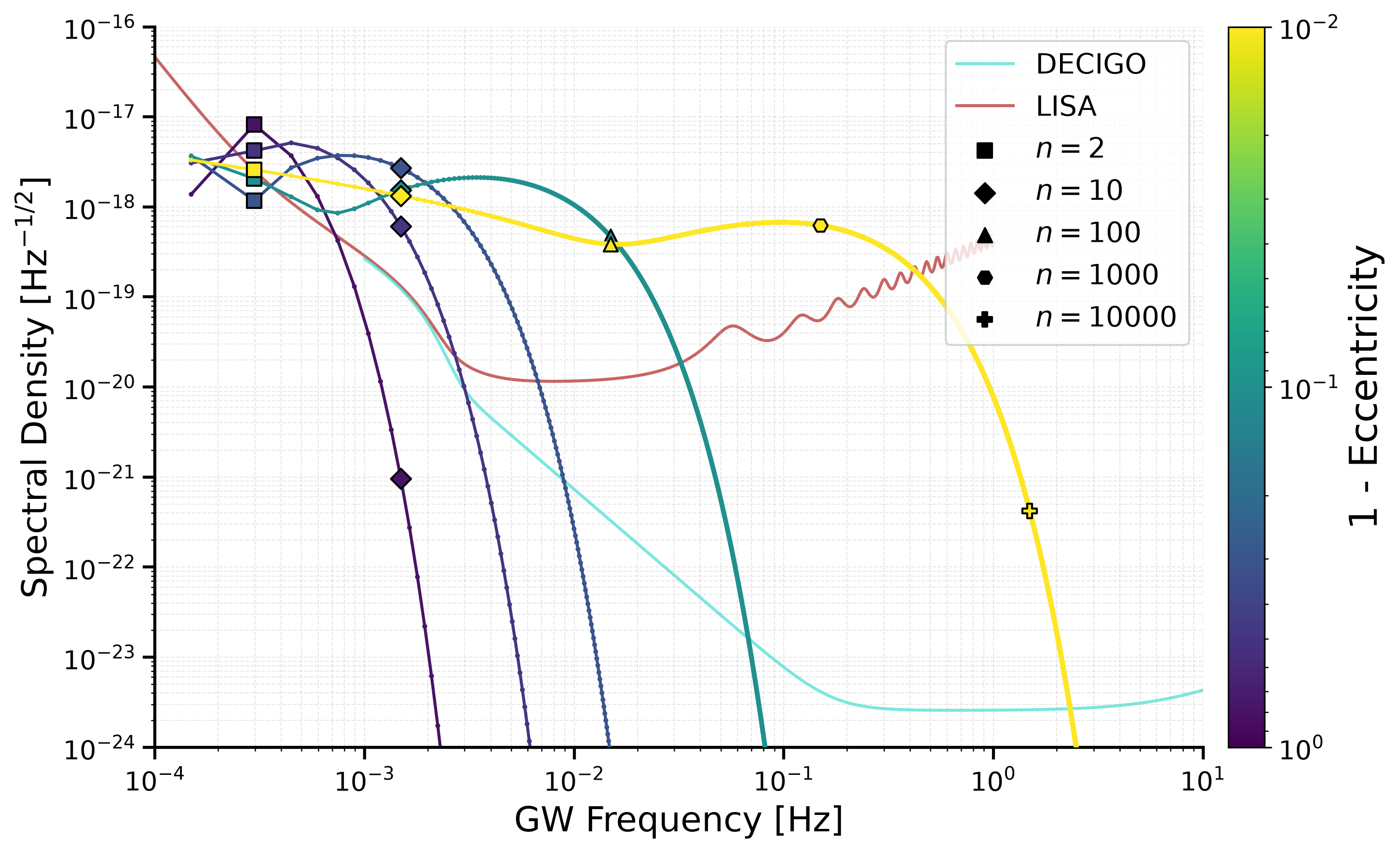}
    \caption{Spectral density as a function of frequency for a fiducial source at varying eccentricities. The fiducial source has fixed component masses of $30~M_\odot$, a semi-major axis of $3~R_{\odot}$, and a distance of $10~\text{kpc}$. Assumed eccentricities of $e=[0.2, 0.5, 0.7, 0.9, 0.99]$ are shown and denoted by the colorbar, which plots $1-e$ on a logarithmic scale. Markers highlight specific harmonic numbers. The cyan and red curves show the \acp{ASD} for DECIGO and \ac{LISA}, respectively. }
    \label{fig:pretend}
\end{figure}

In addition to the per-harmonic analysis, we compute the total \ac{S/N} contributed by all harmonics. 
This total \ac{S/N} represents the full detectability of each binary, accounting for its eccentric orbit. 
However, it assumes that a particular eccentric source can be individually identified rather than its harmonics being misconstrued as individual circular sources~\citep{2024MNRAS.531.2817M}. 
Figure~\ref{fig:pretend} shows the spectral density for a fiducial compact binary source with $30~M_\odot$ components (chirp mass of $26.1~M_\odot$) and semi-major axis $3~R_\odot$ (orbital frequency of $1.5 \times 10^{-4}~\text{Hz}$) at varying eccentricities, compared to the \ac{LISA} and DECIGO \acp{ASD} used in this work. 
At higher eccentricities, the source has resolvable harmonic contributions at higher frequencies, pushing significant harmonic content into the DECIGO sensitive band. 
At extreme eccentricities of $e \gtrsim 0.9$, detectable harmonics can span multiple orders of magnitude in frequency. 

\section{Observability of Dual-Band Sources} \label{sec:results}

\begin{figure*}
    \centering
    \includegraphics[width=\textwidth]{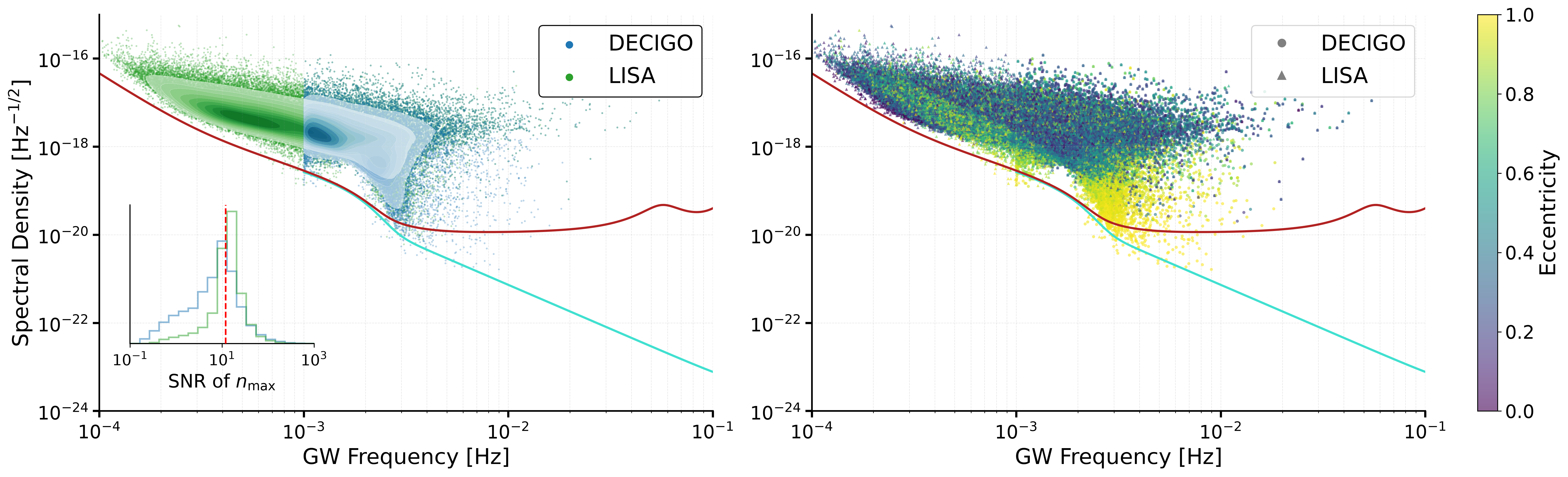}
    \caption{Spectral density of the maximum \ac{S/N} harmonic at its corresponding \ac{GW} frequency for all \acp{DCO} in our populations with a total \ac{S/N} greater than $12$. Cyan and red curves show the \acp{ASD} for DECIGO and \ac{LISA}, respectively. \textit{Left:} Detectable sources for \ac{LISA} (green) and DECIGO (blue), with contours marking 10\% quantiles of the distribution. The distributions of the maximum \ac{S/N} harmonic for each detector is shown in the inset, with the dashed red line marking the assumed total \ac{S/N} threshold for detectability. \textit{Right}: The same detectable sources as in the left panel, but colored by their eccentricity. Note that since we only plot the harmonic with the maximum \ac{S/N} for each system, points that correspond to highly-eccentric systems can lie below the \ac{ASD} of the detectors, since their total \ac{S/N} across all harmonics still exceeds our assumed \ac{S/N} threshold.}
    \label{fig:alldcos}
\end{figure*}

With our synthetic Milky Way population of \acp{DCO} in hand, we turn to assessing the detectability of individual sources by LISA and/or DECIGO and derive estimates of the total number of detectable sources by each detector across our \ac{DCO} source classes. 
We begin by examining all of our simulated DCOs without accounting for relative weighting or source lifetimes. In Figure~\ref{fig:alldcos}, we show the spectral density of the highest \ac{S/N} harmonic of all surviving binaries in our population that exceed a total \ac{S/N} of 12~\citep[c.f.][]{2020ApJ...898...71B,2020A&A...638A.153K} compared to the \ac{LISA} and DECIGO spectral sensitivities. 
For clarity, we only plot the spectral density of the eccentric harmonic with the maximum \ac{S/N} ($n_\text{max}$, which will have the highest vertical displacement above the noise curve compared to all other harmonics). 
The max \ac{S/N} harmonic is given by 
\begin{equation}
    n_\text{max} = \max_n \left\{ \sqrt{\frac{h_{c,n}^{2}}{f_n}} - \text{ASD}(f_n) \right\}
\end{equation}
where $\sqrt{h_{c,n}^{2}/f_n}$ is the spectral density of the $n^\text{th}$ harmonic, $h_{c,n}$ is the characteristic strain of the $n^\text{th}$ harmonic (Equation \ref{hc}) and $f_n$ is the frequency at the $n^\text{th}$ harmonic. This means that for each DCO, the plotted frequency changes with eccentricity, and the same binary can have different plotted frequencies depending on the detector for which the \ac{S/N} is being assessed. 

Circular binaries ($e \approx 0$) emit primarily at the second harmonic ($n=2$) where they produce a single, monochromatic frequency. These sources will form a specific locus above the noise curve determined by the \ac{S/N} threshold. In contrast, eccentric sources generally emit across many harmonics, allowing individual sources to be observable across various frequencies (see Figure~\ref{fig:pretend}). In Figure \ref{fig:alldcos} we only show the maximum \ac{S/N} harmonic to illustrate how consequential each harmonic can be towards detectability. 
One can see that systems can often fall just above or even slightly below the noise curve, particularly for DECIGO. 
These systems are generally eccentric systems with broadband frequency emission, and although the total \ac{S/N} exceeds our prescribed detection threshold, the \ac{S/N} of the peak harmonic $n_\text{max}$ alone does not; the inset panel of Figure~\ref{fig:alldcos} demonstrates this explicitly. 

The transition to higher frequencies occurs on increasingly short timescales due to the rapid acceleration of orbital decay near merger driven by GW emission. For example, a circular \ac{BBH} with component masses of $10~M_\odot$ will spend $\approx 5 \times 10^4~\text{yr}$ evolving from $10^{-3}$ Hz to $10^{-2}$ Hz yet only $\approx 10^2~\text{yr}$ years evolving from $10^{-2}$ Hz to $10^{-1}$ Hz, a factor of $\approx 500$ in duration. Thus, despite DECIGO's increased sensitivity at higher frequencies, individual sources will spend relatively little time within the DECIGO-sensitive band before merger when compared to a source with the same chirp mass in the LISA-sensitive band. The distribution of sources in Figure \ref{fig:alldcos} reflects a population weighted towards lower frequencies, where DCOs spend the majority of their observable lifetime. 

Although the full population of sources in Figure~\ref{fig:alldcos} has utility in showing the general location of Milky Way systems in \ac{GW} spectral density space, it does not quantify the number of sources that we would expect \ac{LISA} or DECIGO to detect during their mission lifetimes. 
We now quantify the number of observable binary sources in our simulated population for each detector. To this end, we calculate the quantity $N_\text{detect}$, which represents the expected number of individually-detectable binaries of a given merger type within the Milky Way that are observable by a particular detector. 

The quantity $N_\text{detect}$ for each merger type can be computed as:
\begin{equation}
    N_\text{detect} = f_\text{detect} \cdot N_\text{target} \label{eq:ndet}
\end{equation}
where $f_\text{detect}$ is the fraction of binaries that are detectable in each of our Milky Way realizations and $N_\text{target}$ is the number of \acp{DCO} of a particular type that are generated in a single Milky Way instance, scaled to the total mass formed in the galaxy. The detectable fraction $f_\text{detect}$ is given by the sampling weights associated with detectable target binaries divided by the sum of sampling weights: 
\begin{equation}
    f_\text{detect} = \frac{\sum_{i=1}^{N_\text{binaries}}(\theta_{\text{target},i}\cdot w_{\text{total},i})}{\sum_{i=1}^{N_\text{binaries}} w_{\text{total},i}}.
\label{eq:fdetnum}
\end{equation}
Here, $\theta_{\text{target},i} = 1$ is one if the $i$-th source is detected (\ac{S/N} $> 12$) by the detector of interest and $\theta_{\text{target},i} = 0$ otherwise, and $w_{\text{total}}$ is the total population weight calculated in Equation~\ref{eq:weights}.  

We can now calculate the number of binaries by merger type, $N_\text{target}^\text{DCO}$, where $\text{DCO}$ is either \ac{BBH}, \ac{BHNS}, or \ac{BNS}, by 

\begin{equation}
    N_\text{target}^\text{DCO} = \left\langle \mathcal{R_{\text{target}}} \right\rangle \cdot M_{\text{SF, MW}}.
\label{ntarget}
\end{equation}
Here $\left\langle \mathcal{R_{\text{target}}} \right\rangle$ is the average number of \acp{DCO} of a particular type formed per star-forming mass, integrated over all metallicities and $M_{\text{SF, MW}}$ is the star-forming mass of the Milky Way (i.e. the total mass of every star ever formed in the Milky Way).

\begin{figure*}
    \centering
    \includegraphics[width=\textwidth]{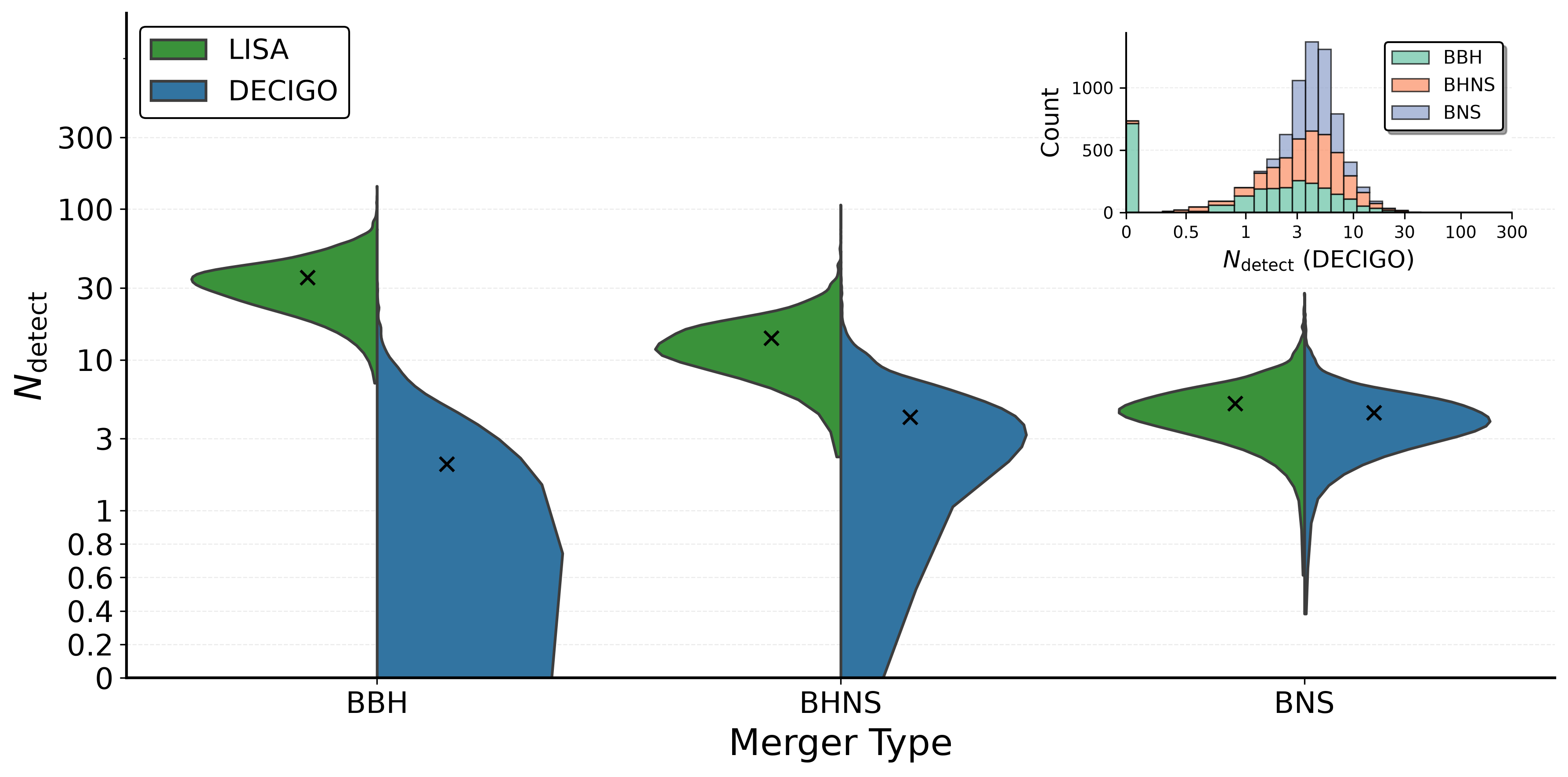}
    \caption{Violin plot of the expected number of detections $N_\text{detect}$ for each \ac{DCO} merger type and for each detector (DECIGO: blue, right; \ac{LISA}: green, left). Markers show the median of each distribution. The inset is a stacked histogram of $N_\text{detect}$ for DECIGO-detectable sources in each Milky Way instance. Note that below $N_\text{detect}=1$ the axes scaling transitions from logarithmic to linear. Ranges of $N_\text{detect}$ are also given in Table~\ref{tab:ntarget}. }
    \label{fig:violin}
\end{figure*}

Figure \ref{fig:violin} shows the distribution of $N_\text{detect}$ across all population realizations for each binary type and detector. 
Given the lower-frequency sensitivity of \ac{LISA} and more binaries existing in this range of orbital frequencies, it is expected to detect more compact binary systems; \acp{BBH} especially concentrate at frequencies where \ac{LISA} is better suited since they evolve through higher \ac{GW} frequencies more rapidly. DECIGO, although not sensitive to the frequencies that the majority of the population inhabits, is consistent across binary types; the median number of detections for each binary type is similar due to the interplay of more massive systems spending less time in the DECIGO frequency range and more of these target systems occupying this frequency range. This can be seen in Table \ref{tab:ntarget}, which provides $N_\text{target}$ of each merger type and $N_\text{detect}$ for each detector. 
We also highlight the predicted number of ``dual-band'' detections, which are sources that are detectable in both \ac{LISA} and DECIGO. We find that most DECIGO-resolvable sources are also resolvable by \ac{LISA}. The \ac{BBH} systems are almost entirely dual-band, whereas $98\%$ of \ac{BHNS} systems and $91\%$ of \ac{BNS} systems detectable by DECIGO are also detectable by \ac{LISA}. 
Although more \ac{BNS} systems occupy the frequency range of \ac{LISA} than DECIGO, these systems emit less power in \acp{GW} and thus DECIGO's improved sensitivity at higher frequencies compensates, leading to a comparable number of detectable \ac{BNS} sources between the two detectors. It is important to note, however, that we only present projected Milky Way detections, and $N_{\text{detect}}$ for DECIGO will be higher when accounting for the larger horizon distance (see Section \ref{sec:discussion}).

\begin{table*}[t!]
    \centering
    \caption{The expected number of target systems, $N_\text{target}$, and expected number of \ac{LISA}, DECIGO, and dual-band detections, $N_\text{detect}$, for each merger type. 
    $N_\text{detect}$ values give the median and 90\% credible interval of the distribution, calculated based on our $2610$ realizations.
    Numbers in parentheses are for a pessimistic common envelope assumption, as described in Section~\ref{subsec:binary_evolution}.
    }
    \label{tab:ntarget}
    \begin{tabular}{ c | c c c } 
        \hline \hline
        \textbf{} & \textbf{BBH} & \textbf{BHNS} & \textbf{BNS} \\ \hline
        $N_\text{target}$ & $11.56 \times 10^5$\ ($4.55 \times 10^5$) & $5.38 \times 10^5$\ ($2.17 \times 10^5$) & $17.73 \times 10^4$\ ($2.34 \times 10^4$) \\
        $N_\text{detect,LISA}$ & $35.3^{+25.16}_{-16.57}\ (11.6^{+9.1}_{-6.0})$ & $13.9^{+13.0}_{-6.9}\ (5.5^{+5.6}_{-2.8})$ & $5.1^{+5.0}_{-2.4}\ (0.5^{+0.6}_{-0.2})$ \\
        $N_\text{detect,DECIGO}$ & $2.0^{+8.2}_{-2.0}\ (0.7^{+3.1}_{-0.7})$ & $4.2^{+7.3}_{-3.2}\ (1.5^{+3.0}_{-1.2})$ & $4.5^{+4.5}_{-2.2}\ (0.4^{+0.5}_{-0.2})$ \\
        $N_\text{detect,dual}$ & $2.0^{+8.1}_{-2.0}\ (0.7^{+3.0}_{-0.7})$ & $4.1^{+7.3}_{-3.1}\ (1.4^{+2.9}_{-1.2})$ & $4.1^{+2.1}_{-2.1}\ (0.3^{+0.5}_{-0.2})$ \\ \hline
        
    \end{tabular}
\end{table*}

\section{Properties of Observable Sources} \label{sec:props}

\begin{figure*}
    \centering
    \includegraphics[width=\textwidth]{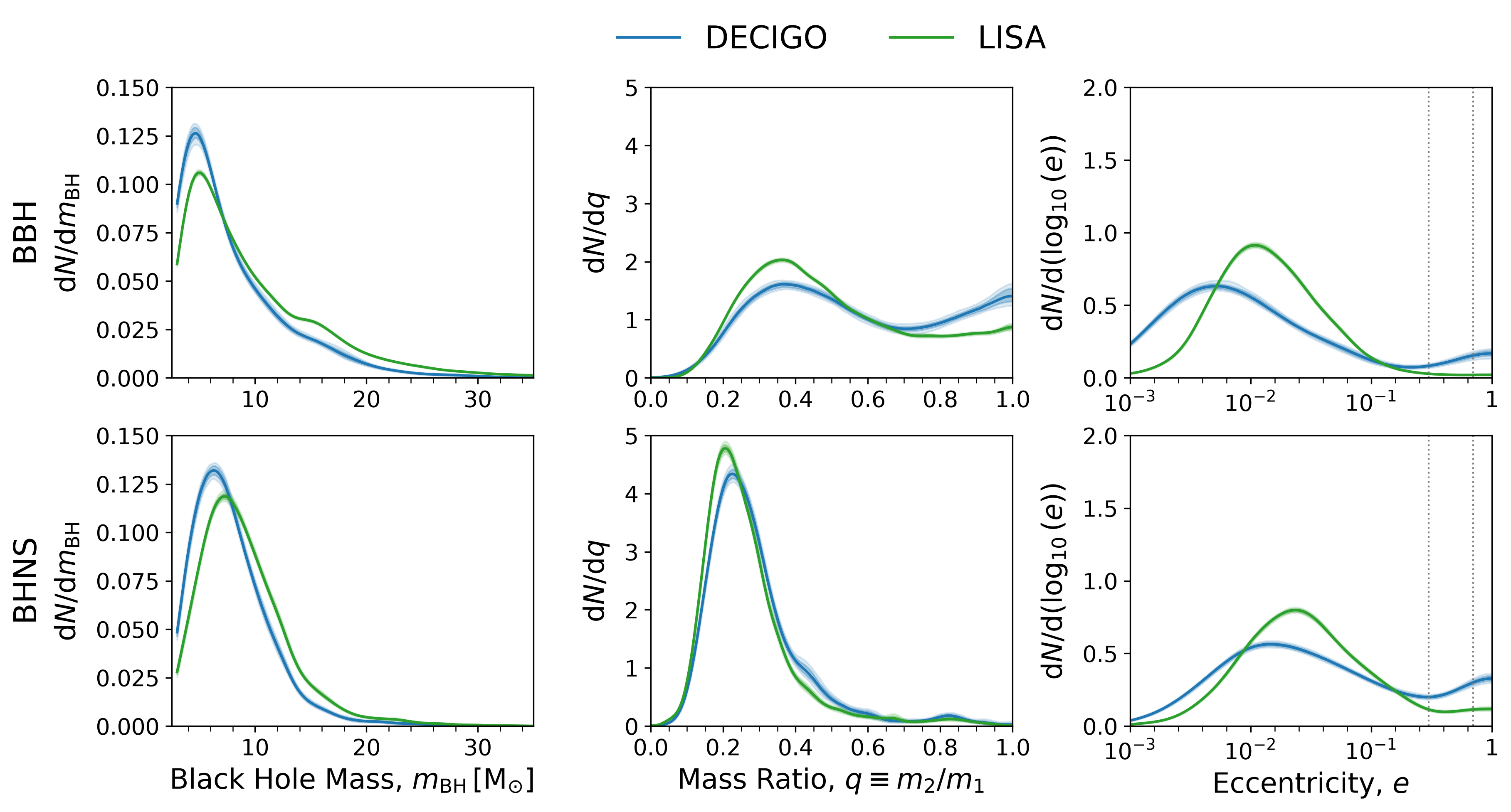}
    \caption{Properties of observed \ac{BBH} (top row) and \ac{BHNS} (bottom row) systems in DECIGO (blue) and \ac{LISA} (green). We show the distributions of black hole mass (left column, including both primary and secondary black holes for the \ac{BBH} population), mass ratio (center column), and eccentricity (right column); for \ac{BNS} the eccentricity distribution looks similar to the \ac{BHNS} eccentricity distributions. Vertical dashed lines in the rightmost column mark eccentricities of $0.3$ and $0.7$ for visualization purposes. Medians of the distributions are shown with solid lines, with 1-$\sigma$ and 2-$\sigma$ uncertainties calculated using bootstrapping shown in the shaded regions. }
    \label{fig:props}
\end{figure*}

As we showed in the previous section, \ac{LISA} and DECIGO are projected to observe compact binary sources in the Milky Way simultaneously. 
However, due to distinct spectral sensitivities, \ac{LISA} and DECIGO may be sensitive to sources that the other detector is not sensitive to. 
For example, one might expect a detector with lower-frequency sensitivity to observe sources at systematically higher eccentricities since they are being observed earlier in their inspirals. However, detectors with better sensitivity at higher frequencies preferentially observe extreme eccentricities since they emit more power in higher harmonic frequencies. 
In Figure \ref{fig:props}, we show detectable source properties projected for each detector. We show 1-$\sigma$ and 2-$\sigma$ uncertainties, obtained using the bootstrapping method in \cite{2022ApJ...937..118W}. 

The leftmost column of Figure~\ref{fig:props} shows the distribution of black hole masses in observed \ac{BBH} and \ac{BHNS} systems. 
The most notable difference between the populations observed by \ac{LISA} and DECIGO is in the low-end part of the mass spectrum, with DECIGO pushing to lower masses than \ac{LISA}. 
This is because lower-mass black holes spend a significantly longer time in the DECIGO sensitive frequency range and lower-mass black holes can receive higher eccentricities from natal kicks, which leads to more harmonic content stretching into the DECIGO band. 
Although DECIGO's reach is larger than \ac{LISA}'s at frequencies $> 10^{-3}~\text{Hz}$, this does not have a significant impact for the detectability of low-mass black hole sources in the Milky Way. 
For example, as shown in Figure~\ref{fig:horizon}, DECIGO's horizon for a $5 M_\odot + 5 M_\odot$ \ac{BBH} at an orbital frequency of $10^{-2}~\text{Hz}$ is $\approx 1~\text{Gpc}$, whereas \ac{LISA}'s horizon for such as a system is $\approx 100~\text{Mpc}$~\citep[c.f. Figure 2 of][]{2022ApJS..260...52W}, both well beyond the extent of the Milky Way. 

The center column of Figure~\ref{fig:props} shows the compact binary mass ratio distributions for BBH and BHNS systems detected by \ac{LISA} and DECIGO. 
Both DECIGO- and \ac{LISA}-detectable sources yield broadly consistent mass ratio distributions. 
The slight preference for DECIGO-detectable systems at symmetric masses is tied to the differences in the DECIGO-detectable mass distribution, which preferences lower-mass black holes and therefore pushes mass ratios to more symmetry.

Lastly, the rightmost column in Figure~\ref{fig:props} shows the eccentricity distribution of Milky Way sources observed in \ac{LISA} and DECIGO. 
For \ac{BBH} and \ac{BHNS}, \ac{LISA} pushes to systematically higher eccentricities than DECIGO near the peak of the distribution. 
This is expected, as the lower-frequency sensitivity of \ac{LISA} observes systems earlier in their inspiral when less of their birth eccentricity has been dissipated by \ac{GW} emission. 
However, we see that DECIGO has an increase in support for systems at high eccentricities ($e \gtrsim 0.3$) than \ac{LISA}.
The reason for these more extreme eccentricities in DECIGO is twofold: (1) DECIGO is sensitive to lower black hole masses, where supernova kicks are less suppressed by fallback and lead to higher typical post-supernova eccentricities, and (2) DECIGO's significant improvements in sensitivity at $f_\text{GW} > 10^{-2}~\text{Hz}$ makes it more sensitive to contributions from higher eccentric harmonics, which contribute to more of the total \ac{S/N} at more extremal eccentricities (see Figure~\ref{fig:pretend}). 
We note that at $e \gtrsim 0.3$, the strain begins to be dominated by higher ($n>2$) eccentric harmonics, which is approximately where we see the deviations in the detectable eccentricity distribution between \ac{LISA} and DECIGO. 
This again stresses the importance of including the full harmonic content of eccentric compact binary sources when determining their detectability. 
\section{Discussion} \label{sec:discussion}
\begin{figure*}[t]
    \centering
    \includegraphics[width=\textwidth]{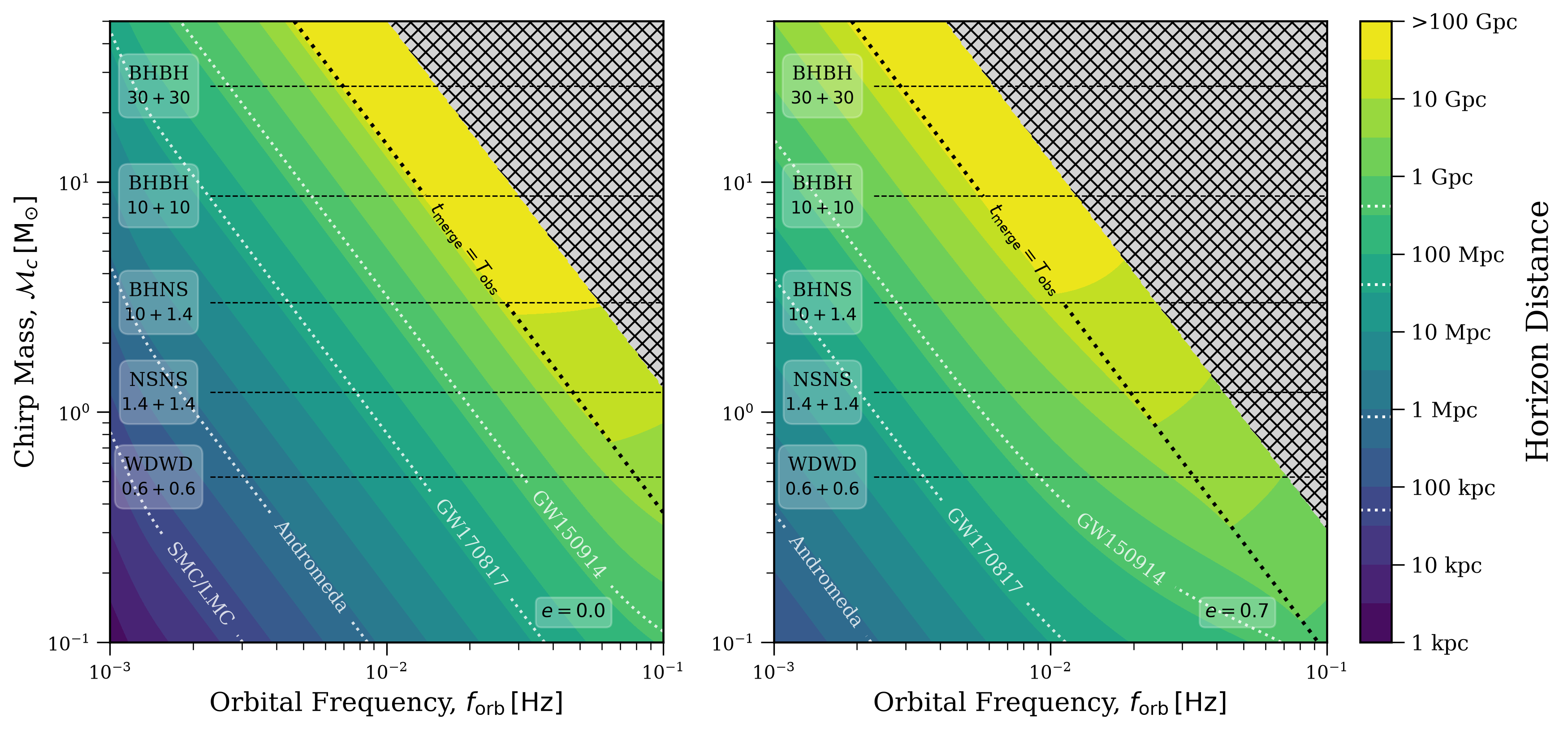}
    \caption{Horizon distance for DECIGO as a function of chirp mass and orbital frequency, assuming circular binaries (\textit{left)} and binaries with eccentricity $e = 0.7$ (\textit{right}). Dashed horizontal lines mark chirp masses of fiducial sources, and white dotted lines mark a few reference (luminosity) distances. The black dotted line marks where the remaining inspiral time is less than an assumed mission lifetime of $8~\text{yr}$, and the hatched region marks systems that merge in $1~\text{yr}$ where the stationary approximation used for \ac{S/N} calculations is invalid.}
    \label{fig:horizon}
\end{figure*}

As shown in Section \ref{sec:results}, both LISA and DECIGO are expected to observe compact binary sources in the Milky Way, a fraction of which will be observed simultaneously as dual-band sources. DECIGO's overall quantity of resolvable Milky Way sources is more limited compared to LISA's, since compact binaries inspiral quickly at the frequencies at which DECIGO is sensitive and are therefore intrinsically rare at a given point in time.
However, DECIGO's increased sensitivity at high frequencies, along with GW power increasing at higher frequencies for a compact binary inspiral, allows DECIGO to extend its reach to extragalactic sources. In Figure \ref{fig:horizon} we show the horizon distance\footnote{The horizon distance is the distance at which a source can be detected at a given \ac{S/N} when maximizing over extrinsic parameters such as orientation, polarization, and sky position.} as a function of chirp mass and orbital frequency for DECIGO. 
At an orbital frequency of $10^{-2}~\text{Hz}$, DECIGO would be able to detect a $1.4~M_\odot+1.4~M_\odot$ \ac{BNS} ($20~M_\odot+20~M_\odot$ \ac{BBH}) out to $\sim 10~\text{Mpc}$ ($\sim 100~\text{Mpc}$), a volume that includes hundreds (tens of thousands) of galaxies. 
Although this work focuses exclusively on Milky-Way sources, DECIGO's reach extends far beyond the local group and will observe inspiraling compact objects out to cosmological distances. 

Although we explore the detectability of various binary compact objects in both LISA and DECIGO bands, we note that this study does not attempt to perform parameter estimation for dual-band sources. However, inference for observations in multiple detectors has been shown to improve parameter estimates~\citep[e.g.,][]{2016MNRAS.462.2177K, Middleton+2026:2026ApJ..1010...19M}. 
In particular, the extended frequency coverage and differing detector orientations of dual-band sources would enable improvements in sky localization and thus distance, inclination, and polarization, parameters that are typically degenerate within a single band. 
Tighter sky localization of dual-band detections would thereby allow for more efficient searches for electromagnetic counterparts to GW signals.
We reserve performing detailed parameter estimation on DECIGO--\ac{LISA} dual-band sources for future work. 

Eccentricity plays a major role in whether a compact binary is detectable in both the \ac{LISA} and DECIGO bands simultaneously, as eccentric binaries emit broadband power that, in extreme cases ($e \gtrsim 0.9$), can substantially contribute to the \ac{S/N} of a signal across multiple orders of magnitude in frequency. 
Given our modeling assumptions for isolated compact binaries, particularly prescriptions used when applying supernova kicks, eccentricities at compact binary birth are typically small. 
Eccentricities diminish further as orbital angular momentum is lost to \acp{GW} over time, extracting eccentricity as systems evolve into the \ac{LISA} and DECIGO bands. 
Our fiducial population models assume mass-proportional supernova kicks and a mass-dependent fallback fraction~\citep{2012ApJ...749...91F}, which leads to systems that contain lower-mass compact objects exhibiting a tail in the eccentricity distribution that extends to high values, whereas higher-mass compact objects (such as black holes $\gtrsim 15~M_\odot$) typically inherit little eccentricity at compact-object formation. 
We note, however, that the underlying supernovae kick magnitude distribution for black holes in binaries is uncertain. 
The orbital properties and proper motions of X-ray binary systems and detached binary systems containing black holes indicate that some black holes must receive large ($\gtrsim 50~\text{km s}^{-1}$) kicks at birth~\citep{2009ApJ...697.1057F,2012MNRAS.425.2799R,2023ApJ...952L..34K,2024MNRAS.527L..82D,2025PASP..137c4203N}. 
Furthermore, observations of \ac{BBH} mergers from ground-based \ac{GW} detectors hint at formation channels other than isolated binary evolution having a significant contribution to the overall population of \ac{BBH} mergers~\citep{2021ApJ...910..152Z,2023ApJ...955..127C,2025ApJ...988..189C}. 
Many of these channels, such as dynamical formation and merger in dense star clusters~\citep{2018PhRvD..98l3005R,2018PhRvD..97j3014S,PhysRevLett.120.191103,2024A&A...683A.186D} and the evolution of hierarchical triples~\citep{2017ApJ...841...77A,2017ApJ...836...39S,2018ApJ...863....7R,2019MNRAS.488...47F}, predict eccentricities that are systematically higher than those for isolated field binaries. 
The eccentricity estimates from our population, and therefore the number of anticipated dual-band sources, can be interpreted as a lower limit given the exclusion of other potential high-eccentricity channels. 

\section{Summary \& Conclusions} \label{sec:conclusion}

In this work, we provide predictions for the detection rate, population properties, and locations of \acp{BBH}, \acp{BHNS}, and \acp{BNS} in the Milky Way detectable by the upcoming space-based \ac{GW} detector \ac{LISA}, and the proposed decihertz mission DECIGO. We placed particular emphasis on sources that could be observed simultaneously by both detectors. 
Our findings are as follows:
\begin{enumerate}
    \item Applying realistic galactic kinematics alters which \ac{DCO} sources are detectable, but does not significantly affect the total number of detectable sources by \ac{LISA} or DECIGO. The detectability of \ac{BNS} systems is most affected by incorporating Galactic kinematics (Figure \ref{fig:histgala}). Nevertheless, binary motion through the Milky Way is important to include for DCO population synthesis to obtain accurate predictions for future observatories.
    \item LISA is predicted to detect $\sim 30\text{--}100$ Milky-Way \acp{DCO} and DECIGO is predicted to detect $\sim 3\text{--}30$ Milky-Way \acp{DCO} in an 8-year mission with our default population assumptions. If a pessimistic common envelope scenario is assumed, these numbers change to $8\text{--}32$ and $0\text{--}5$ for \ac{LISA} and DECIGO, respectively. Most, but not all of DECIGO's detections are observable simultaneously in in \ac{LISA}. 
    Dual-band detections could have significant utility in providing precision parameter estimates and sky localization. 
    \item The higher-order harmonic emission produced by eccentric binaries substantially increases the probability that \acp{DCO} will reach the DECIGO band, and thus increases the likelihood that such compact binaries will span both the LISA and DECIGO bands simultaneously due to harmonic content extending over multiple orders of magnitude in frequency. 
    \item Despite the relatively low number of detectable Milky Way \acp{DCO} by DECIGO, its \ac{DCO} horizon extends far beyond the Galaxy and Local Group (Figure \ref{fig:horizon}). Determining extragalactic \ac{DCO} detection rates for DECIGO will be an important avenue for future work. 

\end{enumerate}

This work shows how future space-based \ac{GW} detectors can work in tandem to uncover the demographics of the Milky Way's hidden population of \acp{DCO}. 
Paired with complementary electromagnetic missions such as Gaia and Roman, millihertz and decihertz \ac{GW} detectors will inevitably lead to a better understanding of compact object formation and compact object properties in our galaxy. 
Furthermore, dual-band sources offer the potential for increased detection confidence and better measurement precision, helping to unravel more detailed aspects of the lives of compact binaries and their progenitors.

\begin{acknowledgments}
MZ gratefully acknowledges funding from the Brinson Foundation in support of astrophysics research at the Adler Planetarium. The Flatiron Institute is funded by the Simons Foundation. KB acknowledges support from the Falco DeBenedetti Career Development Professorship and NASA ATP Grant 80NSSC24K0768.
\end{acknowledgments}



\software{This work made use of the following software packages: \texttt{astropy} \citep{astropy:2013,astropy:2018,astropy:2022,astropy_21262391}, \texttt{Jupyter} \citep{2007CSE.....9c..21P,kluyver2016jupyter}, \texttt{matplotlib} \citep{Hunter:2007}, \texttt{numpy} \citep{numpy}, \texttt{pandas} \citep{mckinney-proc-scipy-2010,pandas_21500199}, \texttt{python} \citep{python}, \texttt{scipy} \citep{2020SciPy-NMeth,scipy_15366870}, \texttt{COSMIC} \citep{2020ApJ...898...71B}, \texttt{gala} \citep{2017JOSS....2..388P,Gala_17890972}, \texttt{h5py} \citep{collette_python_hdf5_2014}, \texttt{legwork} \citep{2022JOSS....7.3998W,2022ApJS..260...52W,legwork_v1}, \texttt{seaborn} \citep{Waskom2021}, and \texttt{tqdm} \citep{tqdm_21624223}.
This research made use of \texttt{cogsworth} and its dependencies \citep{Wagg+2025:2025JOSS...10.7400W,2025ApJS..276...16W}. 
This research has made use of the Astrophysics Data System, funded by NASA under Cooperative Agreement 80NSSC21M00561.
Software citation information aggregated using \texttt{\href{https://www.tomwagg.com/software-citation-station/}{The Software Citation Station}} \citep{software-citation-station-paper,software-citation-station-zenodo}.}


\bibliography{main}{}
\bibliographystyle{aasjournalv7}

\end{document}